# EVOLUTIONARY FEATURES OF POLAR AND NON-POLAR CORONAL HOLES DURING SOLAR CYCLE 24 AND THE RISING PHASE OF CYCLE 25

**Olga Andreeva**

**Crimean Astrophysical Observatory, RAS, Nauchny, Russia, 298409**

**email: olga.a7@gmail.com**

**Abstract.** This paper presents the results of the analysis of the evolution of coronal holes (CHs) on the Sun during the period May 13, 2010 – March 20, 2022, covering Solar Cycle 24. Our study uses images in the extreme-ultraviolet iron line (Fe XII 193 Å) obtained with the Atmospheric Imager Assembly of the Solar Dynamics Observatory (AIA/SDO). To localize CHs and determine their areas, we used the Heliophysics Event Knowledgebase (HEK). We separate the CHs into *polar* and *non-polar* and study the evolutionary features of each group. During this period, an asymmetry between the Northern (N) and Southern (S) Hemispheres (N-S or hemispheric asymmetry) is detected both in the solar activity (SA) indices and in the localization of the maximum areas of the *polar* and *non-polar* CHs. It is shown that the hemispheric asymmetry of the areas of *polar* and *non-polar* CHs varies significantly over time and that the nature of these changes is clearly related to the SA cycle. We find that for most of the period, the *polar* CHs were predominated generated in the S- hemisphere while the *non-polar* CHs were dominant in the N- hemisphere. It is found that the maximum and minimum of the hemispheric imbalance in the areas of *non-polar* CHs are close in time to the maximum and minimum of the asymmetry of the SA indices (the number and areas of sunspots). The maximum hemispheric imbalance of the *polar* CH areas is observed at the maximum of Cycle 24, and the minimum imbalance is found at the cycle minimum. These results confirm our assumption that these two types of CHs are of a different nature and that the *non-polar* CHs, like sunspots, are elements of the general magnetic activity.

## 1. INTRODUCTION

Coronal holes are areas of the Sun that are magnetically open into the interplanetary space and are therefore important in heliospheric and space weather studies. CHs have a significantly lower density and temperature than the typical background corona (Munro and Withbroe, 1972; Withbroe and Wang, 1972). Their magnetic field configuration is open and divergent (Altschuler et al, 1972; Levine et al., 1977; Pneuman et al., 1978). They are the sources of high-speed solar wind streams (Krieger et al, 1973; Sheeley et al., 1976; Kovalenko, 1983; Veselovsky, 1984; Rozelot, 1983; Obridko et al., 1986) which give rise to recurrent geomagnetic storms. In appearance, CHs are located in areas of low coronal emission and nearly unipolar magnetic field. They are most readily observed in the X-ray, EUV and radio wavelengths that originate in the corona (Lowder et. all, 2017).

Sanchez-Ibarra and Barraza-Paredes (1992) divided all CHs into two classes, equatorial and polar, according to their topological relationship to the polar regions. A typical polar CH (CH_pol) appears as a dark ribbon in the polar region extending to the low latitude region. In turn, equatorial CHs are observed at low latitudes within the sunspot formation zone, where active regions (ARs) develop, and appear as isolated islands that are not related to polar regions. The term ”equatorial holes” does not seem to be optimal, because this class formally includes non-polar CHs located away from the equator. From this perspective, the terms “isolated” (Yazev, 2010) or “non-polar” CHs (CHs_nonpol) are more appropriate (Bilenko and Tavastsherna, 2016). Insley et al. (1995) pointed out that these two classes of CHs are two populations that differ in their rotation patterns and developmental characteristics during the solar cycle.

CHs are an integral part of the solar activity (SA) cycle because they represent the Sun’s open magnetic field. The evolution of CHs is closely related to the evolution of the large-scale solar magnetic fields. It is also known that ARs play an important role in the formation and subsequent evolution of CHs. The close connection between these phenomena has been noted repeatedly (Bohlin and Sheeley, 1978; Sheeley and Harvey, 1981). Nevertheless, the mechanism of the origin and evolution of polar, midlatitude, and low-latitude CHs is not completely understood.

In the standard model of the solar dynamo (see, e.g., Hoyng, 1993), the initially dipole poloidal field at the solar minimum is converted by differential rotation into the strong toroidal field observed at the solar maximum. During the activity minimum, open-field regions above the poles (polar coronal holes) reach their maximum expansion, while the number of low-latitude regions of a closed, strong field (ARs and sunspots) is minimal. As the activity cycle progresses, more sunspots appear, and the polar coronal holes become smaller. Small, low-latitude coronal holes appear at this time, but the total area of the Sun covered by CHs decreases as the number of sunspots increases. The connection between these two manifestations of the magnetic evolution of the Sun was first investigated by Bravo and Otaola (1989). Later, Bravo and Stewart (1994, 1997) showed that there is a close relationship between the evolution of the areas of polar coronal holes, estimated from K-coronagraph observations, and the number of sunspots. Akhtemov et al. (2020) note that non-polar CHs can contribute significantly to the total magnetic field of the Sun. This suggests a close connection of non-polar CHs with the operation of the global solar dynamo.

The goal of this work is to investigate the evolutionary features of polar and non-polar CHs using the extensive observational material obtained by the AIA/SDO instrument in the Fe XII 19.3 nm line for almost the entire period of its operation (May, 13 2010-March, 20 2022). This study is a continuation of the studies of Andreeva et al. (2020), Andreeva, Malashchuk (2020), and others, but over a more extended period. Here, we want to clarify the contribution of polar and non-polar CHs to the evolution and hemispheric asymmetry of large-scale solar activity.

## DATA AND METHODOLOGY

Our study is based on observational data obtained for almost 12 years by the Atmospheric Imaging Assembly instrument aboard the Solar Dynamics Observatory in the Fe XII 19.3 nm line (https://solarmonitor.org/index.php). As in our earlier works, the tool chosen for extracting information about the CHs areas was a set of SPoCA - Spatial Possibilistic Clustering Algorithm procedures, described in detail by Barra et al. (2009) and Verbeeck et al. (2014). This software allows us to segment the EUV images and distinguish CHs, ARs, and quiet Sun. To localize CHs and determine their areas (Sch), we used the Heliophysics Events Knowledgebase (Hurlburt et al., 2012) (http://www.lmsal.com/hek/hek_isolsearch.html), which collects the CH information after SPoCA processing every 4 hours. As a result of our processing, a set of daily total areas of CHs for the period May, 13 2010 – March, 20 2022 was obtained for all varieties of CHs. 18783 CHs were analyzed during this period.

In our work, we define as CHs_pol the CHs that begin in the polar regions, i.e., from latitude 90°, and extend to lower latitudes depending on their development and cycle phase, sometimes to middle and even low latitudes. CHs_nonpol are isolated CHs, not connected with the pole. Most often, these are mid- and low-latitude CHs, but sometimes CHs_nonpol appear at relatively high latitudes. An example of the two types of CHs is given in Fig. 1. In addition, we adopt that the area of a CH crossing the equator is divided into two parts, and each of them refers to the corresponding hemisphere, depending on its location. The contribution of such CHs is quite small because their number is less than 7% of the total number of CHs. Under these assumptions, we identified and studied 8848 polar and 9935 non-polar CHs. The total number of observed CHs was 9547 in the northern hemisphere and 9236 in the southern hemisphere.

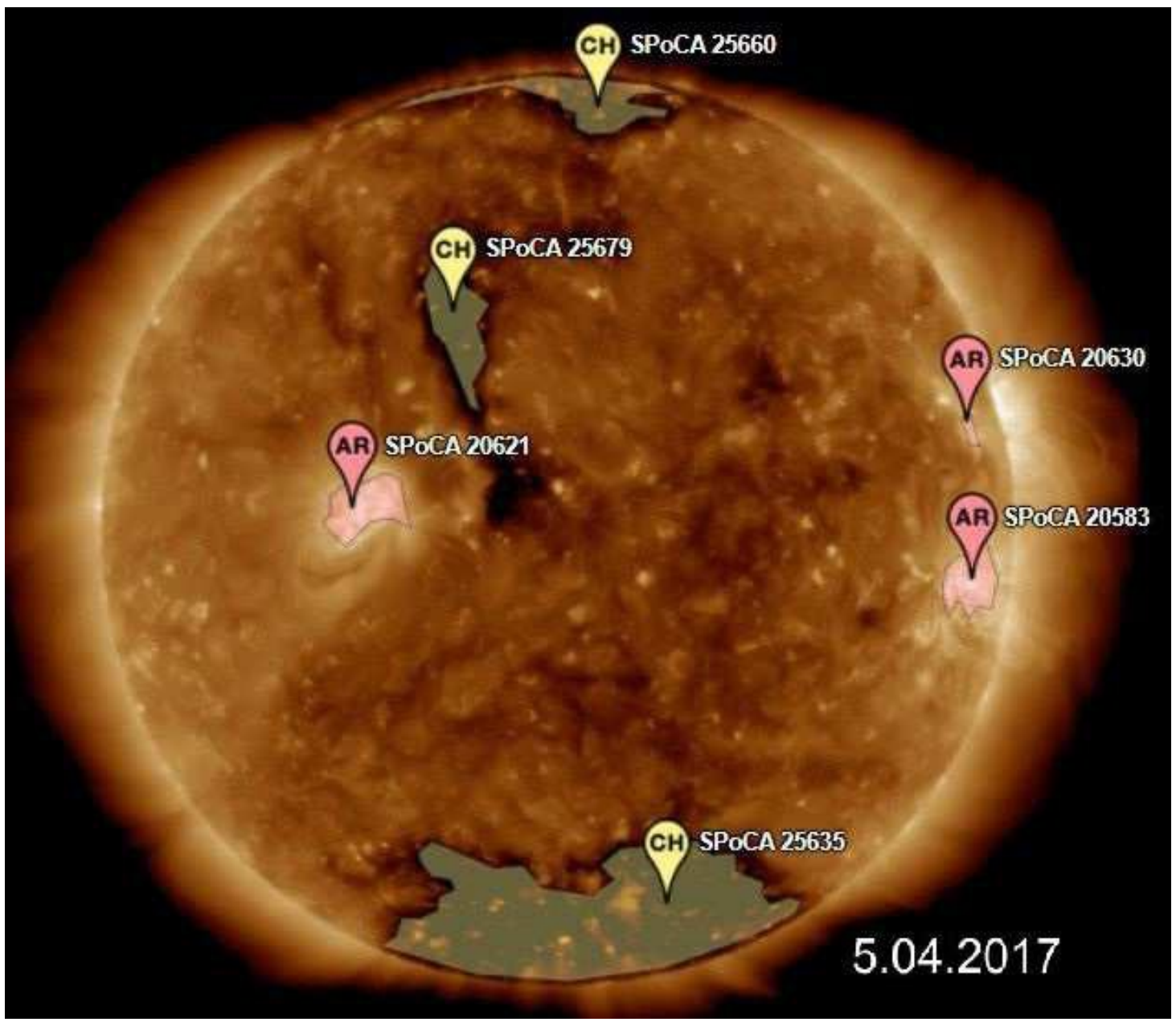

**Fig. 1.** Image of the Sun obtained by SDO/AIA on April 5, 2017 in the Fe XII 19.3 nm line. The regions on the solar disk marked “CH” are coronal holes extracted from the EUV image with the SPoCA method. The CHs with numbers SPoCA 25660 and 25635 are polar; SPoCA 25679 is non-polar. The dark formations on the Sun’s disk labeled “AR” are active regions.

It is generally accepted that the solar activity indices - the sunspot number (SSN) and areas (Ssp) of sunspots reflect the 11-year solar cycle and, therefore, are related to the solar dynamo. On the other hand, CHs, large areas of open magnetic flux, also reflect the solar dynamo processes. In order to statistically investigate the relationship between CHs and sunspots, we consider cyclic variations in their areas. The daily SSN data for the entire solar disk and separately for hemispheres are taken from the website of the Royal Belgian Observatory https://wwwbis.sidc.be/silso/datafiles; the sunspot areas are taken from the website http://solarcyclescience.com/AR_Database/daily_area.txt . In this study, we consider both raw data on the daily areas of sunspots and coronal holes, and their values smoothed over 6 and 13 months.

## 3. VARIATIONS OF CORONAL HOLES AND SA INDICES

The temporal variations of the SA indices (SSN, Ssp) and Sch for the period of investigation are shown in Figs. 2 and 3. Panels (a) in these figures show changes in the sunspot activity in Cycle 24 and in the growing phase of Cycle 25. The thin lines reflect the overall course of SA during this time, as determined by all SSNs, Ssp; the two thick curves below represent spot activity for the same parameters but in the hemispheres (solid –N and dashed –S, respectively) . We can see that the generation of sunspots in the hemispheres occurred unevenly. For SSN and Ssp, the first maximum of the 24th cycle (2012) is due to the predominance of sunspot generation in the northern hemisphere, and the second maximum in 2014 – in the southern hemisphere.

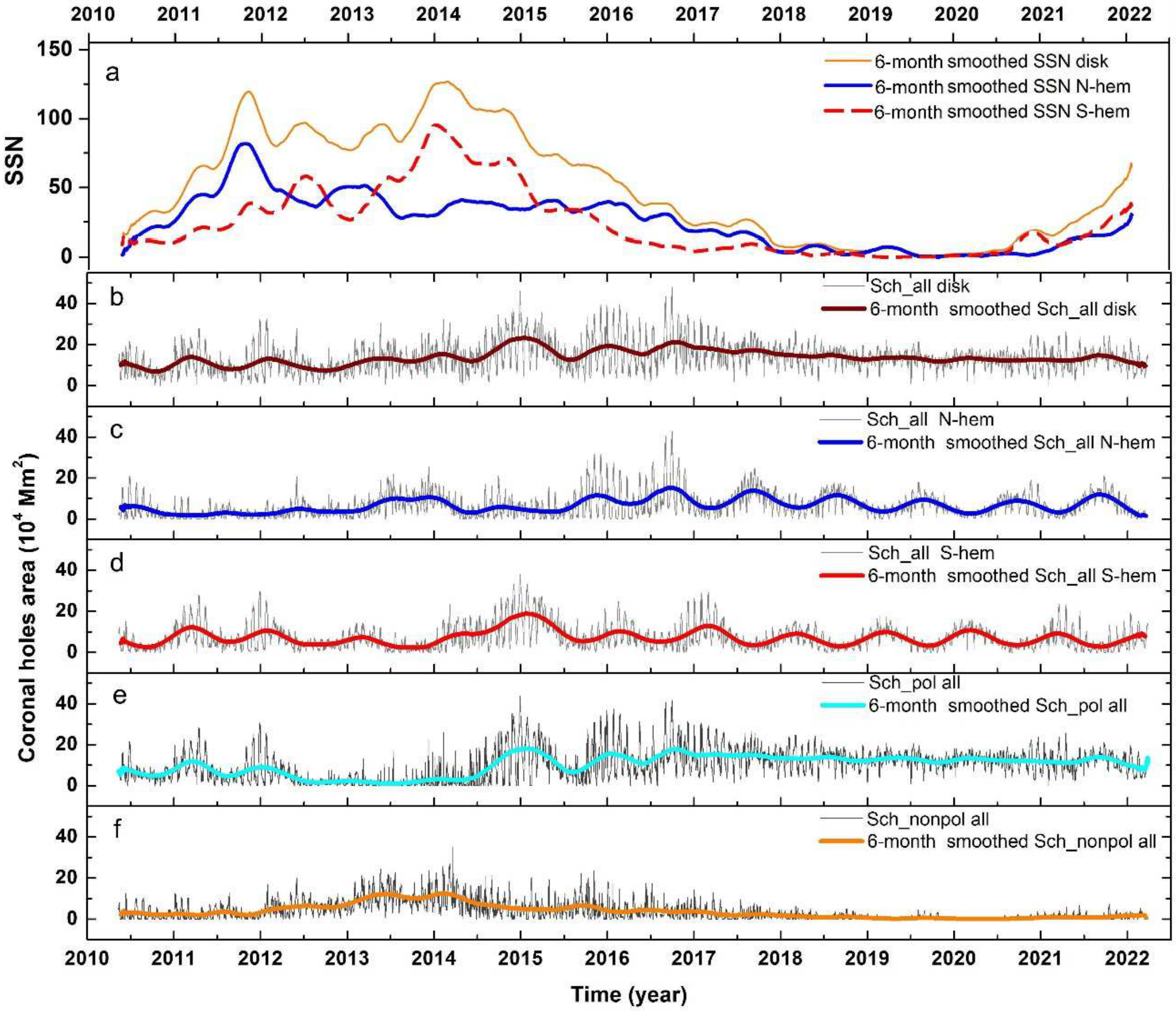

**Fig. 2.** Variations of the sunspot number index and daily total coronal hole areas from May 5, 2010, to March 20, 2022. The panels from top to bottom show: (a) - Smoothed six-monthly SSN sunspot number indices for the entire solar disk and separately for the northern and southern hemispheres. (b) - Sch of the entire visible surface of the solar disk; (c, d) - Sch in the N- and S-hemispheres, respectively; (e, f )- Sch of all polar and all non-polar on the visible solar surface; panels (b-f) show smoothed semiannual values of the areas of different types of coronal holes against their raw data

In this work, we consider cyclic variations of the Sch on the entire visible surface of the solar disk, separately in each hemisphere, and investigate the contribution of the two types of CHs to the total dynamics of SA in the period under consideration. This is reflected in panels (b - f) of Fig. 2. It should be noted that the visible quasi-periodic oscillations in Figs. 2c,d are an artifact due to the tilt of the solar rotation axis. It appears in the hemispheres and is absent in the total CHs over the entire disk (Fig. 2b). We see that during Cycle 24 and the early phase of Cycle 25 the solar dynamo operated differently in the hemispheres in terms of both sunspot and CH generation. We observe pronounced peaks in the hemispheric dominance of Ssp and Sch. During the growth phase in 2011-2012 and 2015, the southern hemisphere led in the Sch maximum. The northern hemisphere dominated at the second maximum and in the declining phase of Cycle 24.

Panels e, f of Fig. 2 show the division of all the areas of the studied CHs into the areas of polar (Sch_pol) and non-polar (Sch_nonpol) CHs. 2 maxima of Sch_pol are observed, which fall in 2011-2012 and 2015 - the growth and decline phases of SA. At the end of the decline phase and at the minimum between cycles 24 and 25 (June 2018 – June 2021), the total area of polar CHs approaches the average level of values - about $(12.5 \pm 0.8) \times 10^4$ $Mm^2$. At the same time, the maxima of Sch_nonpol 2013-2014 (Fig. 2f) agree with the second maximum of Cycle 24 determined by sunspots (see Fig. 2a). We see that the total areas of non-polar CHs have low values at the beginning of the investigated period, while these CH practically disappear during the declining phase of Cycle 24 and at the minimum of Cycles 24-25. They already appeared in the growing phase of Cycle 25. While in the growth phase and the first maximum in the northern hemisphere, all Sch (Fig. 2c) were minimal, the spot activity there is pronounced (see Fig. 2a – line Ssp N-hem). But, interestingly, there was quasi-simultaneous dominance in the southern hemisphere, both in terms of sunspots (see Fig. 2a-the light curve) and in the total area occupied by coronal holes (Fig. 2c). We noted such behavior in our earlier papers (Andreeva and Malashchuk, 2020), where we did not divide CHs into polar and non-polar during the second maximum and the recession branch of 2014-2015.

Figure 3 shows the dynamics of solar activity during the period under study in the northern and southern hemispheres of the Sun. Panel (a) shows the course, smoothed for 13 months, of the sunspot area data for the entire disk of the Sun in the thin line, and for the N and S hemispheres in the thick lines (solid and dashed, respectively). Just as for the sunspot numbers, two maxima of cycle 24 Ssp are pronounced. The first peak is determined by the activity of the southern hemisphere, the second by the northern hemisphere. We can also note that in the rising phase of Cycle 25 (after June 2020), the S hemisphere still dominates in both, of the sunspot number (N-hem $10.4 \pm 7.9$; S-hem $15.9 \pm 8.9$) and the areas (N-hem $(0.9 \pm 0.8) \times 10^2$ µHem; S-hem $(1.5 \pm 0.9) \times 10^2$ µHem).

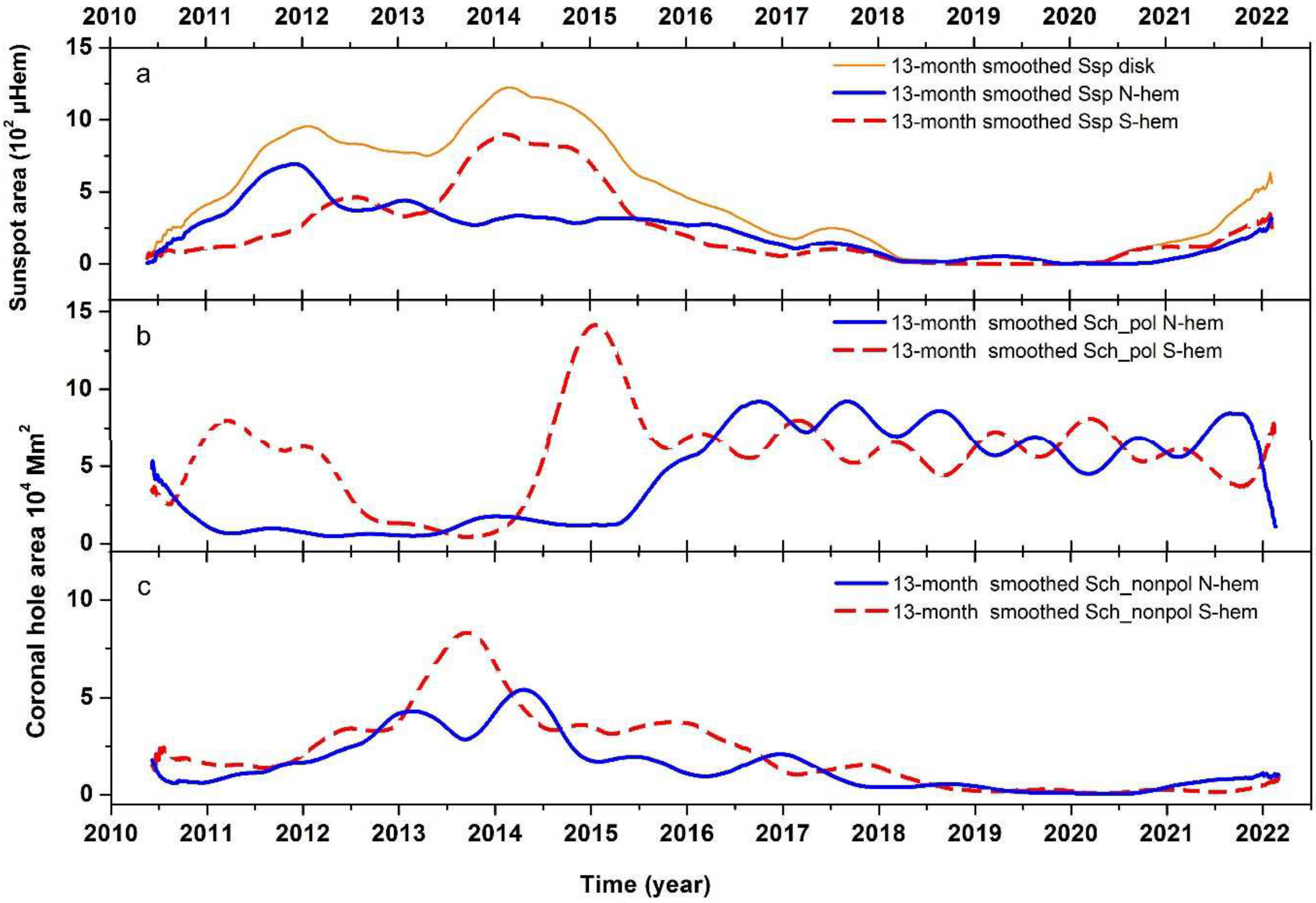

**Fig. 3.** Dynamics of the areas of sunspots and two types of coronal holes in the N and S hemispheres from May, 13 2010 to March, 20 2022. The panels show smoothed over 13 months daily total areas of sunspots (a), polar (b), and non-polar (c) coronal holes

An analysis of the dynamics of polar and non-polar coronal holes by the hemispheres revealed the determining role of the southern hemisphere (dashed line in Fig. 3b) in the generation of polar CHs (peaks 2011-2012 and 2015). This was reflected in the overall pattern of all polar coronal holes (Fig. 2e), all S hemisphere coronal holes (Fig. 2d), and all visible solar surface coronal holes (Fig. 2b). Similarly, we can note the special role of the northern hemisphere in the appearance of non-polar coronal holes. The Sch_nonpol maximum of 2013-2014 (Fig. 3 c – solid line) can be seen in the general picture of all non-polar coronal holes (Fig. 2f) and all coronal holes of the N hemisphere (Fig. 2c) and the solar disk (Fig. 2b).

## 4. HEMISPHERIC ASYMMETRY OF SOLAR ACTIVITY IN THE SDO EPOCH

Solar activity is only roughly equivalent in the northern and southern hemispheres of the Sun. A detailed study of various spot formation indices shows a fairly significant N-S asymmetry, i.e., there is "asynchrony" in the work of the northern and southern hemispheres of the Sun.

N-S asymmetry is most often studied for sunspots (see, for example, Fig. 4a). On the scale of the 11-year cycle, this asymmetry is reduced primarily to the excess of the total area and number of sunspot groups in one of the hemispheres, as well as the non-synchronous latitudinal distribution of sunspot formation centers (Badalyan, 2009, 2011; Nagovitsyn et al., 2010), differences in the epochs of extremum and shape of 11-year cycle curves in different hemispheres.

Most often, the value of the north-south asymmetry is determined as defined by Vitinsky (1973): $\mathbf{A=(I_N-I_S)/(I_N+I_S)}$, where $\mathbf{I_N}$ and $\mathbf{I_S}$ are the values of the activity indices for the northern and southern hemispheres of the Sun. The index **A** with the plus sign indicates the dominance of the N hemisphere activity, the minus sign – S hemisphere activity.

We calculated and analyzed the hemispheric asymmetry of such solar activity indices as the SSN and Ssp during the study period. In our case, the SSN and Ssp excess varied quasi-periodically. First, it was observed in N, then in S, at the branch of the decline and minimum again in N, and at the beginning of cycle 25 again in the S hemisphere (Fig. 4a for Ssp).

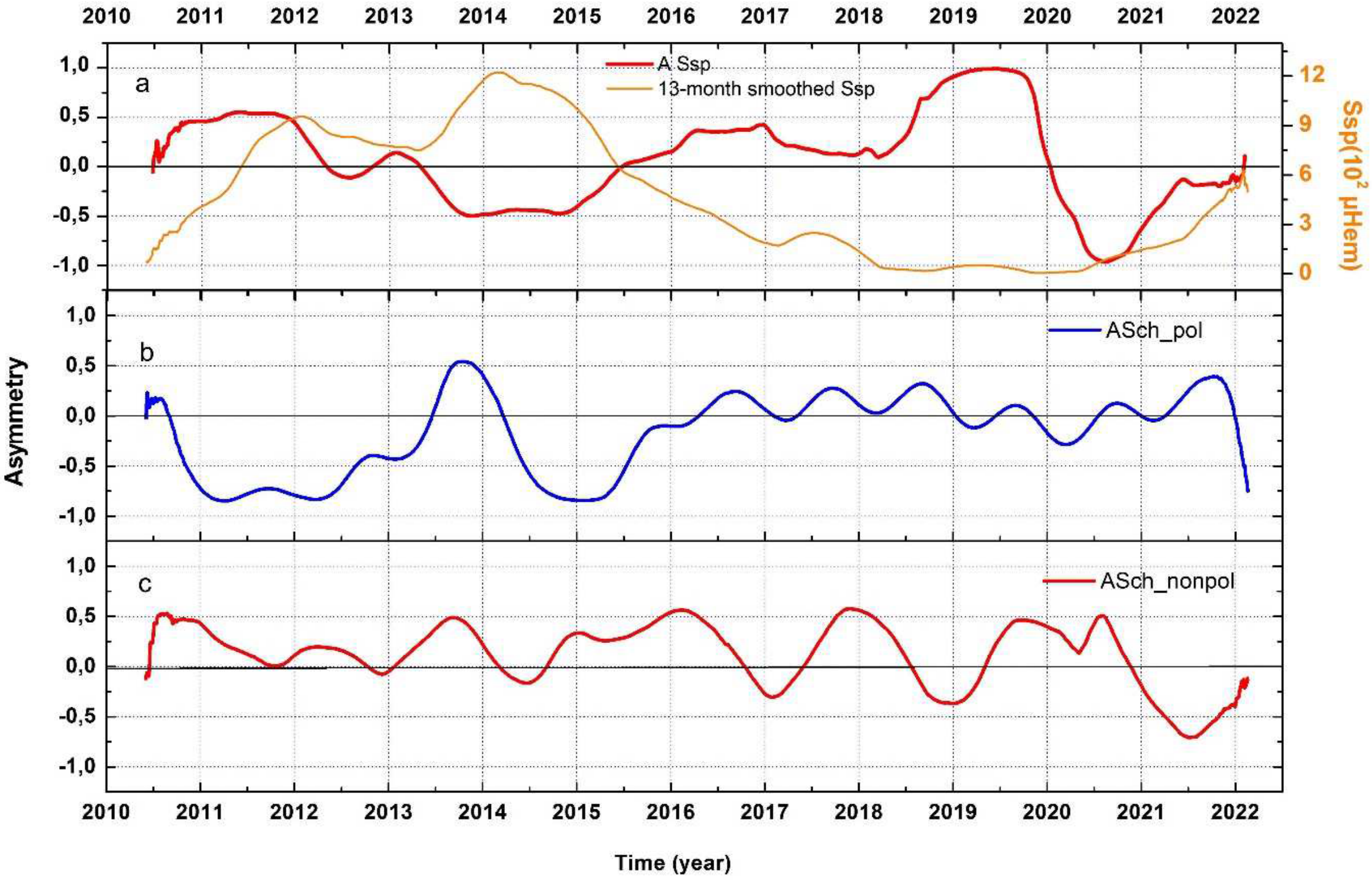

**Fig. 4.** Hemispheric asymmetry of the areas of sunspots and coronal holes from May 13, 2010, to March 20, 2022. (a) – variations of the hemispheric asymmetry coefficient Ssp against the background of the SA profile plotted from the smoothed areas of Ssp over 13 months; (b, c) – profiles of NS asymmetry of the Sch_pol and Sch_nonpol.

Each local 11-year maximum of activity corresponds to a local 11-year minimum of the absolute |A| asymmetry (in our case, this coincided with the middle of 2012 and the beginning of 2013). The increase in asymmetry, both in SSN and Ssp, falls in the growth phase, the second maximum, and the beginning of a new cycle. The N-S asymmetry of spots and their areas was discussed in many works (Newton & Milsom, 1955; Carbonell et al., 1993, Zolotova & Ponyavin, 2007; Badalyan, 2009, 2011; Nagovitsyn et al., 2010 ...), but there are relatively few studies for CHs.

We analyzed changes in the N-S asymmetry profile of the two types of CHs using a rather extensive material. Figure 4b,c show variations in the N-S asymmetry of CHs_polar and CHs_nonpolar on the solar disk. The southern hemisphere obviously dominates in the generation of CHs_polar. The maximums of the asymmetry of their areas are close in time to the first and second maxima of solar activity in cycle 24 (Fig. 4b).

Let us consider the contribution of the two types of CHs to the NS asymmetry during the period under study. We have analyzed the change in the N-S asymmetry profile of Sch_pol and Sch_nonpol using sufficiently extensive material (Figs. 4b,c). The dominance of the southern hemisphere in the generation of polar CHs is evident for most of the period (Fig. 4b). Only from mid-2013 to early 2014 and during the decline of Cycle 24 and growth of Cycle 25, the Northern hemisphere was dominant in the CHs_pol generation. Since the beginning of 2022, the hemispheric imbalance has increased in favor of the Southern hemisphere. The Sch_pol asymmetry maxima are close in time to the first and second SA maxima of Cycle 24. The Sch_pol asymmetry maximum in the North precedes the second peak of the maximum of Cycle 24. The CHs_pol imbalance minimum occurs at a minimum between Cycles 24 and 25.

For Sch_nonpol, the North mainly leads, but from November 2020 the Southern hemisphere begins to generate CHs_pol more actively (Fig. 4c). There is some periodicity in the change of the dominance of the hemispheres. Just as for the sunspots, the 11-year minimum of the asymmetry module of non-polar CHs falls in 2012-2013.

## 5. CONCLUSIONS

The division of CHs into polar and non-polar ones allowed us to reveal the peculiarities of the evolution of each group. During Cycle 24 and the rising phase of Cycle 25, the N-S asymmetry was detected both in the solar activity indices and in the localization of the maximum areas of polar and non-polar CHs. For most of the period, the polar CHs formed predominantly in the Southern hemisphere, and the non-polar CHs appeared mainly in the North. This affected the general N-S asymmetry of all CHs.

The observed hemispheric imbalance is most pronounced:

- in the number and areas of spots at cycle minimum, and in the transition from Cycle 24 to 25,
- in the areas of polar CHs in the CA maxima of Cycle 24.
- in the areas of non-polar CHs, as well as in the areas of sunspots in the growing phase and at the minimum of Cycle 24

The hemispheric imbalance minimum:

- for polar CHs is observed in the minimum phase of Cycle 24
- in terms of the number and areas of spots falls from March 2012 to early 2013.
- for the number of non-polar CHs falls in the period close to this: from the second half of 2011 to the beginning of 2013.

This confirms our suggestion that these two types of CHs are different by their nature and that the non-polar CHs and sunspots are elements of a global magnetic activity process. These structures behave similarly on time scales smaller than the solar cycle.

Our result shows that asymmetry is a profound phenomenon that appears even on such large structures as open magnetic fields, and it evolves as the cycle progresses.

# ACKNOWLEDGMENTS

The SDO is part of the Living with a Star program of the National Aeronautics and Space Administration. The SDO/AIA data were provided by the Joint Science Operation Center (JSOC). We thank the Heliophysics Event Knowledgebase (HEK) project team for access to the CH databases.

We are grateful to the authors of http://solarcyclescience.com/AR_Database/daily_area.txt for the opportunity to use sunspot area data.

We also thank WDC-SILSO (Royal Observatory of Belgium, Brussels) for the opportunity to use sunspot number data.

This work was supported by the Ministry of Education and Science of Russia (Research No. 1021051101548-7-1.3.8).

# CONFLICT OF INTEREST

The author declare that they have no conflict of interest